\documentclass[sigconf,nonacm]{acmart}
\usepackage{amsmath}
\usepackage{multirow}
\usepackage{tabularx}
\usepackage{array}
\usepackage{listings}
\usepackage{subcaption}
\usepackage{xspace}
\usepackage{enumitem}
\usepackage{pifont}
\usepackage{tikz}

\newcommand{\preprintnames}{}
\newcommand{\preprintaffiliations}{}

\newcommand{\preprintemailgroup}[1]{\csuse{preprintemaildomain:#1}}
\newcommand{\preprintformatemailgroup}[2]{\mbox{\ifcsdef{preprintemailothers:#2}{\{\href{mailto:#1@#2}{#1}\csuse{preprintemailothers:#2}\}@#2}{\href{mailto:#1@#2}{#1@#2}}}}
\def\preprintcollectemail#1@#2\relax{\ifcsdef{preprintemaildomain:#2}{\csgappto{preprintemailothers:#2}{, \href{mailto:#1@#2}{#1}}}{\csgdef{preprintemaildomain:#2}{\preprintformatemailgroup{#1}{#2}}}}

\newcommand{\preprintaffiliation}[2]{\csdef{preprintaffiliation#1}{#2}\gappto\preprintaffiliations{\textsuperscript{#1}#2\par}}
\newcommand{\preprintauthor}[4][]{\author{#2}\affiliation[obeypunctuation=true]{\csuse{preprintaffiliation#3}}\email{#4}\gappto\preprintnames{\mbox{#2\textsuperscript{#3#1}}\quad}\preprintcollectemail#4\relax
}
\newcommand{\preprintauthorbreak}{\gappto\preprintnames{\par}}

\makeatletter
\if@ACM@nonacm
  \renewcommand{\@mkauthors}{\global\setbox\mktitle@bx=\vbox{\hsize=\textwidth
      \unvbox\mktitle@bx
      \centering
      {\Large\sffamily\preprintnames\par}\smallskip
      {\let\department\@firstofone
       \let\institution\@firstofone
       \let\city\@firstofone
       \let\country\@firstofone
       \preprintaffiliations}\smallskip
      {\small\preprintcontacts\par}\medskip
    }}
\fi
\makeatother

\newcommand{\sys}{\texttt{KFC}\xspace}
\xspaceaddexceptions{+}

\definecolor{dslCh}{HTML}{0B4F8A}
\definecolor{dslRing}{HTML}{0070C0}
\definecolor{dslGate}{HTML}{B45309}
\DeclareRobustCommand{\dslcirc}[2]{\smash{\raisebox{0.15pt}{\tikz[baseline=(c.base)]{\node[circle,fill=#1,text=white,inner sep=0pt,minimum size=9.6pt,font=\sffamily\bfseries\fontsize{7.6}{7.6}\selectfont] (c) {#2};}}}}
\DeclareRobustCommand{\dslpill}[2]{\smash{\raisebox{0.15pt}{\tikz[baseline=(c.base)]{\node[rounded corners=4.6pt,fill=#1,text=white,inner xsep=3.2pt,inner ysep=0pt,minimum height=9.6pt,font=\sffamily\bfseries\fontsize{7.4}{7.4}\selectfont] (c) {#2};}}}}

\definecolor{codebg}{RGB}{248,249,251}
\definecolor{codeframe}{RGB}{210,215,222}
\definecolor{codekw}{RGB}{0,75,160}
\definecolor{codepykw}{RGB}{55,65,81}
\definecolor{codehl}{RGB}{224,238,252}
\definecolor{codecomment}{RGB}{90,105,120}
\definecolor{codestr}{RGB}{140,45,45}

\lstdefinestyle{kfcstyle}{
  language=Python,
  basicstyle=\ttfamily\fontsize{6.2}{7.4}\selectfont,
  backgroundcolor=\color{codebg},
  frame=single,
  rulecolor=\color{codeframe},
  framesep=2.5pt,
  xleftmargin=11pt,
  xrightmargin=2.5pt,
  keywordstyle=\color{codepykw}\bfseries,
  keywordstyle=[2]\color{codekw}\bfseries,
  commentstyle=\color{codecomment}\itshape,
  stringstyle=\color{codestr},
  deletekeywords={range},
  morekeywords=[2]{domain,scope,time,channel,ring,buffer,view,done,at,after,reorder_commutative,derive_fill_gate},
  escapeinside={(*@}{@*)},
  numbers=left,
  numberstyle=\tiny\color{codecomment},
  numbersep=4pt,
  stepnumber=1,
  showstringspaces=false,
  breaklines=true,
  columns=flexible,
  aboveskip=2pt,
  belowskip=2pt,
  captionpos=b
}
\begin{document}

\title[KFC: A Language and Compiler for Overlapping Compute and I/O on HBM–HBF GPUs]{KFC: A Language and Compiler for Overlapping \\ Compute and I/O on Hybrid HBM–HBF GPUs}

\preprintaffiliation{1}{\department{School of Integrated Circuits},
  \institution{Peking University}, \city{Beijing}, \country{China}}
\preprintaffiliation{2}{\department{Department of Electronic Engineering},
  \institution{Tsinghua University}, \city{Beijing}, \country{China}}
\preprintaffiliation{3}{\institution{Independent Researcher}}

\preprintauthor[,\textdagger]{Zhuoran Li}{1}{zhuoranli@stu.pku.edu.cn}
\preprintauthor[,\textdagger]{Wei Kong}{2}{kongw24@mails.tsinghua.edu.cn}
\preprintauthor{Xuxiao Yang}{1}{valinor@stu.pku.edu.cn}
\preprintauthor{Zhuohang Bian}{1}{zhbian26@stu.pku.edu.cn}
\preprintauthor{Yibo Zhao}{1}{yibozhao@stu.pku.edu.cn}
\preprintauthorbreak
\preprintauthor{Ling Liang}{1}{lingliang@pku.edu.cn}
\preprintauthor{Guangyu Sun}{1}{gsun@pku.edu.cn}
\preprintauthor{Teng Ma}{3}{stmatengss@gmail.com}
\preprintauthor[,*]{Youwei Zhuo}{1}{youwei@pku.edu.cn}

\newcommand{\preprintcontacts}{\preprintemailgroup{mails.tsinghua.edu.cn}\quad
  \preprintemailgroup{stu.pku.edu.cn}\par
  \preprintemailgroup{gmail.com}\quad
  \preprintemailgroup{pku.edu.cn}\qquad
  \textsuperscript{\textdagger}Equal contribution\qquad
  \textsuperscript{*}Corresponding author}
\begin{abstract}
High Bandwidth Flash (HBF) adds terabyte-scale 3D NAND to the GPU package at HBM-class peak read bandwidth, letting LLM serving keep weights and spilled KV caches on package beyond HBM capacity. When both share the same flash banks, one KV write can stall an entire weight scan for milliseconds. The serving runtime knows which bank a write will lock, while only the kernel knows which tiles it still needs from that bank and which it can read earlier. Meanwhile, GPU compilers keep HBF reads in HBM-tuned pipelines, where deep prefetching exhausts GPU miss tracking and independent consumers re-fetch the same page.
We present \sys{}, a compiler and scheduler that decouples an operator's logical I/O schedule from GPU buffers and flash bank placement. Operators declare tile transfers and their consumers once in a Python-embedded DSL. The compiler lowers this schedule to bounded rings in shared memory or HBM, filled by GPU SMs or base-die DMA, and retains each tile until its last consumer finishes. At launch, the scheduler uses the runtime's page-to-bank map to interleave commutative reads across banks and releases each write once the last tile needed from its target banks reaches staging, so writes overlap the rest of the scan without extra base-die SRAM or FTL changes.
Using physical A100 measurements with calibrated HBF and serving simulation, \sys{} retains 98.3\% of write-free read throughput under erases, and in six-stack H100 serving of the 229\,GB MiniMax-M2.5 it cuts p99 TPOT by up to 2.69$\times$ over sequential execution and p99 TTFT by up to 2.84$\times$ over SlipStream.
\end{abstract}

\maketitle

\section{Introduction}
\label{sec:intro}

\begin{figure}[t]
\centering
\includegraphics[width=\linewidth]{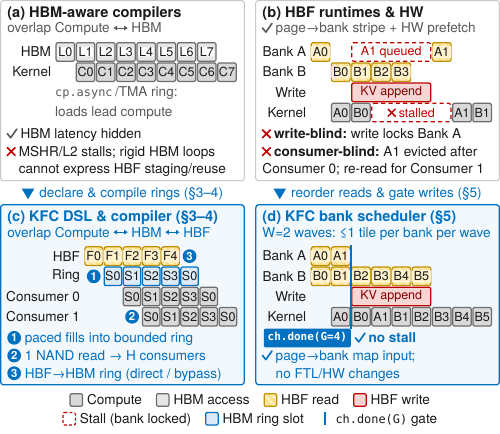}
\caption{HBM--HBF I/O awareness beyond existing compilers and runtimes.
(a)~HBM-aware compilers overlap compute and HBM loads with fixed \texttt{cp.async}/TMA pipelines, which hit MSHR and L2 stalls on HBF.
(b)~Write- and consumer-blind HBF runtimes and prefetchers stall scans when a KV append locks Bank~A and evict shared pages before Consumer~1 reads them.
(c)~\sys's DSL and compiler stage HBF reads through bounded rings shared across consumers on direct or bypass packages.
(d)~\sys's scheduler reads in bank-aware waves to finish Bank~A's reads early and gates the write after the first four reads (\texttt{ch.done(G=4)}) without FTL changes.}
\label{fig:overview}
\end{figure}

Large language model (LLM) inference faces growing on-package memory capacity pressure from two directions.
Frontier Mixture-of-Experts (MoE) models exceed single-GPU High Bandwidth Memory (HBM),
which forces deployments to shard weights across many GPUs at high cost, power, and interconnect overhead~\cite{agrawal2026hbf_hotchips,wang2026flashaccel,kim2026dash,oliveira2026flint}.
Meanwhile, long-context agentic workflows hold tens to hundreds of gigabytes of live key-value (KV) cache per session while pausing for most of their lifetime awaiting tool execution~\cite{kwon2023pagedattention,qin2025mooncake,chen2026storageview,weka_cctraces_2026,exgentic_traces_v2}.
High Bandwidth Flash (HBF) relieves both pressures by stacking 3D NAND on the GPU package at terabyte-scale capacity and HBM-class peak read bandwidth~\cite{ocp_hbf_v070,sandisk2025hbf,ilkbahar2026hbf,agrawal2026hbf_hotchips}.
To preserve full aggregate read bandwidth and spread write wear,
serving systems stripe both weights and KV cache across the same shared HBF stacks.

Placing HBF alongside HBM expands GPU inference from single-tier compute--HBM overlap to GPU--HBF, HBM--HBF, and cross-bank HBF--HBF concurrency.
Inside the package, HBF still behaves like NAND flash while feeding GPU buffers sized for sub-microsecond DRAM.
Flash array reads take microseconds (two orders of magnitude slower than HBM~\cite{wang2026flashaccel,oliveira2026flint}),
and each bank holds only two $4\;\text{KiB}$ page buffers.
Periodic KV appends also trigger hundred-microsecond programs and millisecond erases that lock entire banks~\cite{ocp_hbf_v070,kim2026dash}.
Sustaining throughput on shared stacks therefore requires \textbf{cross-tier staging} (GPU--HBF and HBM--HBF) within tight buffer budgets,
\textbf{cross-consumer reuse} of each fetched page across concurrent readers,
and \textbf{cross-bank write overlap} (HBF--HBF) between writes on cleared banks and reads on active ones (Fig.~\ref{fig:overview}).

Existing GPU compilers and HBF systems fail to support these three mechanisms and impose a programmability barrier.
For cross-tier staging, HBM-aware compilers~\cite{tillet2019triton,nvidia2026cutlass,ding2025tilus,shah2024flashattention3} hide sub-microsecond DRAM reads with shallow \texttt{cp.async} or TMA loops (Fig.~\ref{fig:overview}a),
whereas microsecond HBF latency demands many more tiles in flight.
As \S\ref{sec:eval} shows, naively deepening GPU--HBF \texttt{cp.async} saturates A100's sub-$1\;\text{MiB}$ L2 miss status holding registers (MSHRs) and cuts read bandwidth by $36.4\%$,
while unpaced cross-operator prefetching thrashes L2 and slows active HBM attention by over $2\times$.
For cross-consumer reuse, HBF prefetchers such as SlipStream~\cite{saxena2027slipstream} and serving runtimes~\cite{ha2026h3,kim2026dash} keep banks busy on read-only scans,
yet evict each page after its first reader (Fig.~\ref{fig:overview}b).
Subsequent readers must re-fetch evicted pages from HBF,
which slows 8-query grouped-query attention (GQA) by up to $7.1\times$ unless offset by $8\;\text{MB/stack}$ of base-die SRAM or occupancy-limiting cooperative thread array (CTA) fusion~\cite{zhuang2023mononn}.
For cross-bank write overlap, these HBF systems issue arriving KV appends without tracking remaining kernel reads,
which locks the target bank and stalls striped scans on queued pages (Bank~A in Fig.~\ref{fig:overview}b).
Under millisecond erases, one locked bank slows a $128\;\text{MiB}$ weight projection by up to $14.75\times$,
while hardware write-suspension policies either thrash on repeated pauses or hit per-write caps.
Worse, hand-tuned kernels tie the I/O schedule to buffer management and synchronization. 
Fetching a tile earlier can keep its buffer occupied longer and force the programmer to reschedule buffer reuse.

These stalls and rewrites stem from an abstraction gap at the kernel layer.
Hardware prefetchers and runtimes outside the kernel cannot see tile lifetimes or commutative reduction order,
whereas GPU kernel languages bury both inside fixed HBM loop mechanics.
\textbf{Our key insight is to bring HBM--HBF I/O awareness into the kernel layer by decoupling an operator's logical schedule from physical GPU buffers and flash bank layouts.}
Once an operator states logical transfer timing and producer--consumer dependencies without tying them to specific pipeline stages,
the compiler can bound cross-tier staging within GPU queue and cache limits and retain shared tiles for cross-consumer reuse across package topologies (Fig.~\ref{fig:overview}c).
At launch, the scheduler uses the same schedule and the runtime's page-to-bank map to reorder commutative reads and hold writes until target-bank reads finish.
This overlaps reads and writes across banks without operator edits, base-die staging SRAM, or flash translation layer (FTL) changes (Fig.~\ref{fig:overview}d).

We present \sys{} (Kernel--Flash Coordination),
an HBM--HBF I/O-aware compiler and scheduler composing with diverse serving runtimes on GPU--HBF topologies.
\sys spans three layers, using one declarative schedule for compilation and bank scheduling:
\begin{itemize}[leftmargin=*,topsep=3pt,itemsep=3pt,parsep=0pt]
\item \textbf{Declarative kernel scheduling DSL (\S\ref{sec:dsl}).}
The Python domain-specific language (DSL) \texttt{kf} schedules cooperating roles using clock-free logical time (\texttt{.at(T)}), channels (\texttt{kf.channel}, \texttt{kf.view}), and completion events (\texttt{ch.done(G)}).
The compiler infers ring depths and reader counts from one layout-agnostic program.
External parameters (\texttt{S}, \texttt{K}, \texttt{order}, \texttt{gates}) vary the schedule without loop rewrites.
\item \textbf{I/O-aware verification and multi-topology compilation (\S\ref{sec:compiler}, Fig.~\ref{fig:overview}c).}
The compiler statically verifies schedule legality and finite-ring deadlock freedom,
then lowers one verified schedule graph onto existing on-package memory within L2 MSHR and shared-memory (SMEM) budgets so no extra base-die staging SRAM is needed.
Compact operators lower to CTA-fused \texttt{SMEM-Ring} kernels,
whereas wide operators and cross-operator prefetches lower to decoupled \texttt{HBM-Ring} kernels filled by GPU streaming multiprocessors (SMs) on direct HBF-1/2 or base-die DMA bypass on HBF-3~\cite{kim2026dash} without operator edits.
\item \textbf{Bank-aware in-kernel read--write scheduling (\S\ref{sec:comp_policy}, Fig.~\ref{fig:overview}d).}
At launch, a separate pass reads the runtime's page-to-bank map and flash layout descriptor.
For commutative reductions such as weight projections and attention,
a \emph{wave-interleaved} reordering pass schedules at most one tile per write-target bank per wave to finish its reads early while saturating channels,
and gates each store on \texttt{ch.done($G_w$)} to overlap writes with reads and compute.
\end{itemize}

We evaluate \sys on A100/H100 and calibrated HBF simulation across seven frontier LLMs and five production traces~(\S\ref{sec:eval}).
Decoupled staging and versioned channels speed up wide attention up to $1.63\times$ over CTA fusion and 8-query GQA up to $7.1\times$ over consume-once prefetching.
Under shared-stack KV erases,
wave-interleaved reordering and write gating retain $98.3\%$ of write-free throughput on $128\;\text{MiB}$ weights and beat hardware suspension by over $6\times$.
In six-stack serving of beyond-HBM MiniMax-M2.5, \sys cuts time-per-output-token (TPOT) p99 up to $2.69\times$ over sequential execution and time-to-first-token (TTFT) p99 up to $2.84\times$ over SlipStream.
Across all five traces and HBF-1/2/3 packages, \sys outperforms every baseline within service-level objectives (SLOs) while eliminating weight-write conflicts and $>99.97\%$ of hardware suspends.

\section{Background and Motivation}
\label{sec:background}

\subsection{High Bandwidth Flash Architecture}
\label{sec:bg_hbf}

\begin{figure}[t]
\centering
\includegraphics[width=\columnwidth]{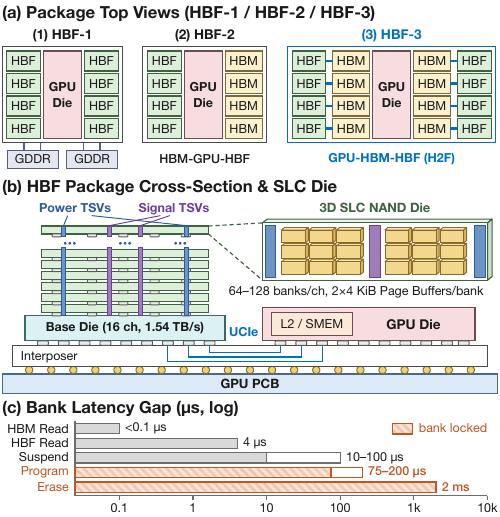}
\caption{HBF package topologies, stack organization, and bank latencies.
(a)~Direct L2-attached HBF-1/2 versus cascaded HBF-3 with HBM-to-Flash (H2F) bypass.
(b)~16-channel 3D SLC NAND stack with bank-striped dies and two $4\;\text{KiB}$ page buffers per bank.
(c)~Log-scale latency gap from HBM and HBF reads to bank-locking programs and millisecond erases.}
\label{fig:hbf_hierarchy}
\end{figure}

HBF brings terabyte-scale 3D NAND capacity onto the GPU package at HBM-class peak read bandwidth~\cite{ocp_hbf_v070,sandisk2025hbf}.
Under the Open Compute Project (OCP) specification, each $512\;\text{GiB}$ stack pairs stacked single-level cell (SLC) NAND core dies with a logic base die across 16 independent channels (Fig.~\ref{fig:hbf_hierarchy}b).
At OCP Speed Grade~2 (SG2), each channel link sustains $96\;\text{GB/s}$ of user payload per direction, or $1.54\;\text{TB/s}$ of peak read bandwidth per stack~\cite{ocp_hbf_v070,wang2026flashaccel},
so six stacks supply $3\;\text{TiB}$ of on-package capacity and $9.2\;\text{TB/s}$ of aggregate read bandwidth.
Unlike DRAM, however, HBF depends on the package path to the GPU and on concurrency across internal flash banks to sustain that bandwidth.

Across industry roadmaps, package topologies differ in whether HBF transfers traverse the GPU L2 cache or bypass it into HBM (Fig.~\ref{fig:hbf_hierarchy}a)~\cite{kim2026hbf_roadmap,kim2026dash}.
Decode-dedicated HBF-1 (GDDR--GPU--HBF) and direct-attached HBF-2 (HBM--GPU--HBF) connect HBF to the GPU over UCIe behind L2,
where L2 misses issue $32\;\text{B}$ sector requests that the base die serves from $4\;\text{KiB}$ NAND pages~\cite{li2026hbfsim_ecnu}.
On HBF-2, each L2 partition separates HBM and HBF queues so microsecond HBF misses do not block sub-microsecond HBM accesses.
Cascaded HBF-3 (GPU--HBM--HBF) instead places HBF behind a custom HBM base die over an HBM-to-Flash (H2F) link,
so base-die DMA can stage pages directly into HBM without occupying GPU SMs or L2 queues.
This H2F path still accesses the same NAND channels and banks.

Inside every stack, reaching channel link bandwidth over microsecond NAND reads requires high bank-level parallelism (Fig.~\ref{fig:hbf_hierarchy}b).
Each channel stripes $4\;\text{KiB}$ pages across independent flash banks spanning the stacked dies.
Each bank senses one $4\;\text{KiB}$ page every $4\;\mu\text{s}$ (roughly $1\;\text{GB/s}$)~\cite{cheong2018ullssd,wang2026flashaccel}
and holds only two $4\;\text{KiB}$ on-die page buffers to serve immediate repeat hits without re-reading the array.
By Little's Law, saturating one $96\;\text{GB/s}$ channel at $4\;\mu\text{s}$ read latency requires
94 active banks per channel  in parallel.
To sustain channel bandwidth, concurrent reads must spread evenly across distinct banks without serializing onto one bank.
$64$-bank channels remain below link rate, whereas $128$-bank channels saturate the $1.54\;\text{TB/s}$ stack link once bank parallelism holds.

Writes and erases break this bank parallelism by locking individual banks for orders of magnitude longer than a $4\;\mu\text{s}$ read (Fig.~\ref{fig:hbf_hierarchy}c).
Programming a $4\;\text{KiB}$ page locks its target bank in \texttt{PROGRAM} for $75\text{--}200\;\mu\text{s}$ while other banks continue serving reads.
Writing the first page of an unerased block also triggers a $2\;\text{ms}$ \texttt{ERASE} lock unless the FTL holds pre-erased free blocks~\cite{ocp_hbf_v070,kim2026dash}.
Enterprise NAND controllers mitigate read--write collisions with Open NAND Flash Interface (ONFI) Program/Erase (P/E) Suspend~\cite{onfi42,wu2012pesuspend},
which pauses an active write or erase after $10\text{--}100\;\mu\text{s}$ to serve an arriving read before resuming.
To prevent repeated interruptions from starving writes, controllers cap how many times each program or erase may be suspended~\cite{wu2012pesuspend}.
These hardware constraints become critical in LLM serving because weights and KV caches share the same HBF stacks.

\subsection{Weights and KV Share HBF Stacks}
\label{sec:bg_traces}

Model weights impose continuous, bandwidth-bound reads on HBF.
Because frontier MoE models exceed one GPU's HBM, deployments keep parameters on on-package flash and stream active weights every decode step.
Serving GLM-5.3 from HBF reads $39\;\text{GB}$ of active weights per step even at \texttt{batch=1}.
These reads span $32\text{--}128\;\text{MiB}$ projection matrices that each exceed GPU L2 capacity ($40\;\text{MiB}$ on A100).

Long-context coding, reasoning, and agentic workflows add spilled KV cache reads and bursty writes to this weight stream~\cite{qwen_bailian_traces,weka_cctraces_2026,exgentic_traces_v2}.
Unlike single-turn chat, multi-turn tool-use sessions accumulate large contexts
(averaging $173\text{K}$ tokens per turn in \texttt{AgentX}~\cite{weka_cctraces_2026})
and pause for most of their lifetime awaiting tool execution~\cite{bian2027tokencake,bian2026tokendance}.
Live KV pools therefore outgrow single-GPU HBM and spill onto HBF alongside weights.
On HBF, KV read volume stays smaller than weight.

On GLM-5.3, scanning a full multi-head latent attention (MLA) prefix reads $7.8\;\text{GB}$ in FP8 per step (over $5\times$ less than active weights), and keeping active turns in HBM trims amortized KV reads to tens of megabytes.
When growing or paused sessions spill, they instead flush hundreds of megabytes of page-aligned KV writes onto flash in bursts~\cite{chen2026storageview,li2026hbfsucks}. 

This read-dominated mix forces weights and spilled KV caches to share all HBF stacks.
Because active weight streaming demands peak read bandwidth on every decode step, dedicating stacks or channels to KV writes permanently sacrifices read throughput even during write-free steps and restricts cross-stack SLC wear rotation~\cite{li2026hbfsucks}.
Serving runtimes therefore stripe both weights and spilled KV pages across all stacks, so continuous weight scans and KV prefix reads contend with bursty KV writes on the same flash banks.

\subsection{Staging, Reuse, and Write Stalls}
\label{sec:bg_pitfalls}

\begin{figure}[t]
\centering
\includegraphics[width=\columnwidth]{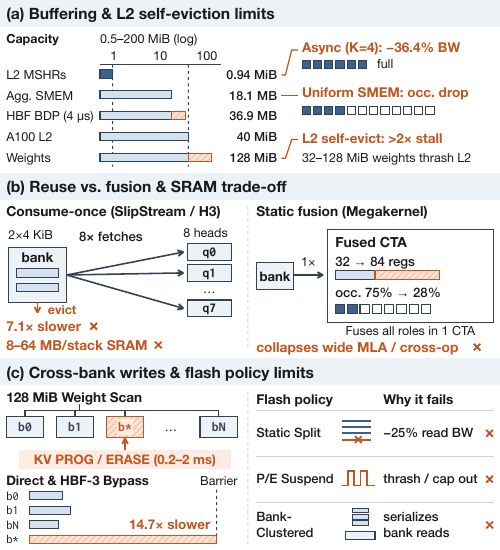}
\caption{Three kernel-layer failures on shared HBF stacks. 
(a)~\textbf{Cross-tier staging} exceeds L2 MSHRs, wastes uniform SMEM, and self-evicts in L2.
(b)~\textbf{Cross-consumer reuse} forces reloads on consume-once prefetching or low occupancy in static CTA fusion.
(c)~\textbf{Cross-bank write overlap} fails as KV writes lock scan banks and defeat static splits, P/E Suspend, and naive bank clustering.}
\label{fig:failures}
\end{figure}

Shared HBF stacks expose three kernel-layer failures (Fig.~\ref{fig:failures}).

\paragraph{Cross-Tier Staging.}
HBM-aware compilers~\cite{tillet2019triton,nvidia2026cutlass,ding2025tilus,shah2024flashattention3} hide sub-microsecond DRAM latency with shallow two- to four-stage \texttt{cp.async} or TMA loops.
Across six stacks at $4\;\mu\text{s}$ read latency, however, HBF's $36.9\;\text{MB}$ bandwidth-delay product (BDP) exceeds A100's $960\;\text{KiB}$ L2 MSHRs by nearly $40\times$ and aggregate $18.1\;\text{MB}$ SMEM by $2\times$ (Fig.~\ref{fig:failures}a).
Deepening \texttt{cp.async} loops spreads misses across different pages and saturates L2 MSHRs before earlier sectors drain,
stalling reads instead of hiding latency.
Inside per-CTA SMEM, uniform staging holds short-lived operands such as SwiGLU's gate and up projections at the deepest stage count,
wasting capacity and capping occupancy.
 On direct HBF-1/2, unpaced prefetching of $32\text{--}128\;\text{MiB}$ weights during attention overflows L2, evicting prefetched tiles before use and contending with attention for MSHRs.
Even on HBF-3, staging weights into HBM with GPU warps still contends for MSHRs and SM load/store units unless offloaded to base-die H2F DMA.
Cross-tier staging must therefore size buffers to per-tensor lifetimes and cap in-flight reads within L2 and MSHR budgets.

\paragraph{Cross-Consumer Reuse.}
Shared HBF pages often feed statically bounded concurrent readers, including $4\text{--}8$ GQA query heads~\cite{grattafiori2024llama3}, up to $23$ \texttt{AgentX} subagents~\cite{weka_cctraces_2026}, and downstream weight consumers.
Prefetchers such as SlipStream~\cite{saxena2027slipstream} and H3~\cite{ha2026h3} hide single-reader latency with $8\text{--}64\;\text{MB/stack}$ of base-die SRAM,
yet evict each page after its first reader.
Once a shared KV prefix spills L2, consume-once eviction forces remaining readers to re-fetch pages,
and wider fan-out overflows each bank's two $4\;\text{KiB}$ page buffers into repeated NAND reads (Fig.~\ref{fig:failures}b).
Static kernel fusion~\cite{zhuang2023mononn,shah2024flashattention3} avoids reloads by merging readers into one CTA, which fits compact GQA.
Fusing wide operators such as MLA, however, inflates register pressure and collapses occupancy,
while mismatched shapes prevent cross-operator prefetching.
Reuse instead requires retaining each staged tile until its last static reader finishes without forcing single-CTA fusion.

\paragraph{Cross-Bank Write Overlap.}
Because a GPU kernel completes only after its slowest page returns, a single $200\;\mu\text{s}$ \texttt{PROGRAM} or $2\;\text{ms}$ \texttt{ERASE} lock from a KV append burst stalls an entire striped weight scan or KV decode (Fig.~\ref{fig:failures}c).
Existing flash and runtime policies cannot eliminate these stalls without hurting read performance.
Device read-priority serves queued reads between writes but cannot preempt active locks.
Static channel partitioning sacrifices read bandwidth even on write-free steps.
ONFI P/E Suspend either thrashes on repeated pause penalties when uncapped,
or exhausts per-write caps early and stalls trailing reads when capped. 
Reading one bank's pages consecutively clears write-target banks early, but serializes flash sensing and loses bank-level parallelism.
These policies fail because they treat the kernel's read order as fixed. In LLM inference, however, weight projections, KV reductions, and attention can consume tiles in any order, and the runtime's page-to-bank map stays fixed within a kernel launch.
Avoiding write stalls therefore requires reordering reads inside the kernel to finish write-target banks early across parallel waves, then gating each write on that bank's last read.

All three failures stem from splitting HBF awareness across the wrong boundary.
External runtimes and prefetchers cannot observe intra-kernel tile lifetimes or commutative reduction order,
whereas existing GPU DSLs and hand-tuned kernels~\cite{tillet2019triton,nvidia2026cutlass,ding2025tilus} remain HBM-only and tie buffering and synchronization to fixed loops.
Resolving these stalls portably requires bringing HBM--HBF I/O awareness into the kernel layer by decoupling logical schedules from GPU buffers and flash banks.
\sys achieves this through a declarative DSL (\S\ref{sec:dsl}), verified lowering to SMEM and direct or bypass HBM rings (\S\ref{sec:compiler}), and launch-time bank-aware scheduling (\S\ref{sec:comp_policy}).

\section{The \sys Kernel DSL}
\label{sec:dsl}

\subsection{Design Overview}
\label{sec:dsl_walkthrough}

Existing GPU DSLs and hand-tuned kernels~\cite{tillet2019triton,nvidia2026cutlass,ding2025tilus} express pipelined execution through low-level mechanics such as modulo slot indices, hard-coded stage counts, barrier wiring, and fixed kernel boundaries.
Because logical transfer timing and tile lifetimes stay implicit in those loops, adapting staging depth, sharing patterns, or write release to different operator shapes or HBF hardware forces manual rewrites and deadlock re-verification.
\sys inverts this design through a Python-embedded kernel DSL (\texttt{kf}) that states logical schedules directly over iteration coordinates and cooperating roles,
elaborating them into a statically verified \emph{schedule graph} from which the compiler derives all execution mechanics.

Two nested scopes keep that graph statically analyzable within one operator definition.
Each \texttt{@kf.kernel} is an asynchronous logical role with a private logical timeline free of physical clock cycles, rather than a fixed CUDA kernel.
An enclosing \texttt{@kf.program} groups cooperating roles and owns the channels between them,
so every producer, consumer, and event waiter is locally visible at compile time.
We present \texttt{kf} from the inside out, starting inside a single kernel (\S\ref{sec:dsl_time})
and lifting to cross-role channels and fill-prefix write gates (\S\ref{sec:dsl_channels}).

\subsection{Intra-Kernel Timing and Buffer Inference}
\label{sec:dsl_time}

\begin{figure}[t]
\centering
\includegraphics[width=\columnwidth]{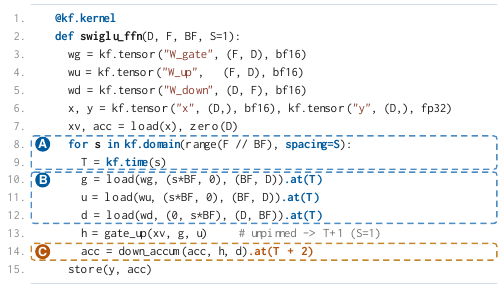}
\captionof{lstlisting}{Single-kernel \texttt{kf} SwiGLU operator over \texttt{BF}-row blocks along \texttt{F}.
Domain~\dslcirc{dslRing}{A} (\mbox{L8--9}) sets logical coordinate \texttt{T}, batching all three weight loads at \texttt{T}~(\dslcirc{dslRing}{B}, \mbox{L10--12}) and pinning \texttt{down\_accum} at \texttt{T+2}~(\dslcirc{dslGate}{C}, L14) behind unpinned \texttt{gate\_up}~(L13).}
\label{lst:dsl_swiglu}
\end{figure}

Inside a \texttt{@kf.kernel}, a \texttt{kf.domain(range(C), spacing=S)} loop sets the logical time for each iteration.
It assigns iteration $c$ the coordinate $T = \texttt{kf.time}(c) = S \cdot c$ (Listing~\ref{lst:dsl_swiglu},~\dslcirc{dslRing}{A}).
Operations pinned with \texttt{.at(...)} at the same coordinate form a submission group,
and groups open in increasing coordinate order.
A group opens once every member of the previous group has issued, meaning asynchronous loads have submitted and compute operations have begun once inputs arrive.
Group members issue independently once inputs and staging slots are ready.

Programmers pin only key schedule anchors, typically loads and late compute or store stages.
Each unpinned operation joins the next pinned group after its preceding pin in program order,
shifting later only if an input is produced in a later group.
In Listing~\ref{lst:dsl_swiglu}, each iteration pairs \texttt{BF} rows of \texttt{W\_gate} and \texttt{W\_up} with matching columns of \texttt{W\_down}.
All three loads batch into group \texttt{T}~(\dslcirc{dslRing}{B}),
while \texttt{down\_accum} is pinned at \texttt{T+2}~(\dslcirc{dslGate}{C}), consuming \texttt{gate\_up}'s reduced output \texttt{h}.
At $S{=}1$, iteration $s{+}1$'s loads occupy \texttt{T+1},
so unpinned \texttt{gate\_up}~(L13) joins \texttt{T+1} alongside the next prefetch without delaying it.

Each \texttt{load} that does not target a cross-role channel receives its own circular staging ring, whose depth the compiler infers from its live span.
A staged tile stays live from its fill group through the group of its last direct reader, inclusive,
so the ring needs as many slots as the peak number of versions live in any single group.
For a load at offset $f$ from \texttt{T} and last direct reader at $r$,
a $C$-iteration loop with step spacing $S$ requires
\begin{equation}
K_{\text{infer}} = \min\!\left(C,\;\left\lceil \frac{r - f + 1}{S} \right\rceil\right)
\label{eq:k_infer}
\end{equation}
slots, and iteration $c$ reuses slot $c \bmod K_{\text{infer}}$ once the prior occupant's fill and direct readers complete.

\begin{table}[t]
\centering
\caption{Inferred staging depths (Eq.~\ref{eq:k_infer}, $S{=}1$) for Listing~\ref{lst:dsl_swiglu}, with all weight loads at \texttt{T} ($f{=}0$).}
\label{tab:dsl_swiglu}
\footnotesize
\setlength{\tabcolsep}{3.0pt}
\begin{tabular}{@{}llccc@{}}
\toprule
\textbf{Weight Tile} & \textbf{Last Reader ($r$)} & \textbf{Live Groups} & \textbf{$K_{\text{infer}}$} & \textbf{Uniform} \\
\midrule
\texttt{W\_gate} & \texttt{gate\_up} (unpinned, $1$) & $[T,\;T{+}1]$ & $\mathbf{2}$ & $3$ \\
\texttt{W\_up}   & \texttt{gate\_up} (unpinned, $1$) & $[T,\;T{+}1]$ & $\mathbf{2}$ & $3$ \\
\texttt{W\_down} & \texttt{down\_accum.at(T+2)} ($2$) & $[T,\;T{+}2]$ & $\mathbf{3}$ & $3$ \\
\bottomrule
\end{tabular}
\end{table}

Applying Eq.~\ref{eq:k_infer} per load gives tensors with different lifetimes inside one loop per-tensor depths.
In Table~\ref{tab:dsl_swiglu}, retiring \texttt{W\_gate} and \texttt{W\_up} a step earlier than \texttt{W\_down} eliminates two staging tiles per CTA relative to a uniform three-stage loop.
Whenever a reader's offset $r$ stays anchored, raising the step spacing \texttt{S} lowers $K_{\text{infer}}$ without editing the loop body, so external tuning can stay within hardware buffering limits.

\subsection{Cross-Role Channels and Fill-Prefix Gates}
\label{sec:dsl_channels}

\begin{figure}[t]
\centering
\includegraphics[width=\columnwidth]{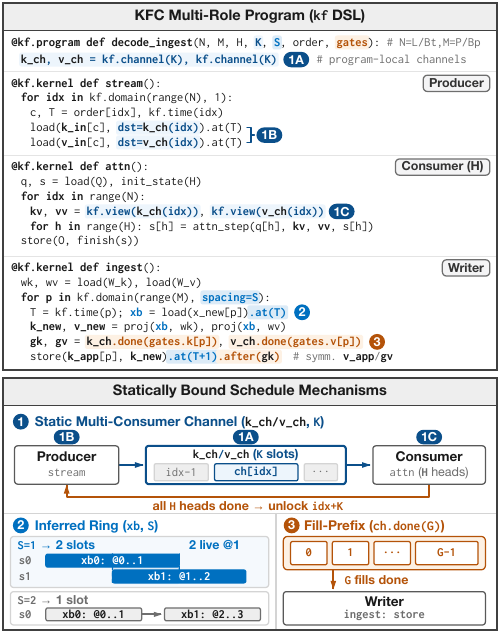}
\caption{Multi-role \texttt{kf} program \texttt{decode\_ingest} over \texttt{N} prefix tiles and \texttt{M} append tiles (top) and the mechanisms bound automatically from logical indices (bottom).}
\label{fig:dsl_overview}
\end{figure}

Cooperating \texttt{@kf.kernel} roles execute asynchronously without a shared clock,
so intra-kernel \texttt{.at(T)} coordinates stop at role boundaries.
An enclosing \texttt{@kf.program} instead declares bounded channels \texttt{kf.channel(K)} (Fig.~\ref{fig:dsl_overview},~\dslpill{dslCh}{1A})
and anchors cross-role coordination on the producer's monotonic iteration index \texttt{idx}.
Fig.~\ref{fig:dsl_overview} illustrates this composition in \texttt{decode\_ingest},
which shares the same producer--channel--writer shape as a weight projection running alongside KV appends.
Inside \texttt{ingest}, local input \texttt{xb} still uses intra-kernel ring-depth inference~(\dslcirc{dslRing}{2}), which yields two overlapped slots at $S{=}1$ and one serial slot at $S{=}2$.

\paragraph{Versioned Multi-Consumer Channels.}
Along \texttt{idx}, a producer role fills logical version \texttt{idx} on each iteration, either by loading into the channel~(\dslpill{dslCh}{1B}) or by computing into it.
The \texttt{.at(T)} pin on \texttt{stream}'s channel loads orders fill submission without creating a local ring.
Consumers read version \texttt{idx} through zero-copy \texttt{kf.view} aliases~(\dslpill{dslCh}{1C}),
spanning either separate consumer roles or statically unrolled query heads inside \texttt{attn}.
Version \texttt{idx} occupies slot $\texttt{idx} \bmod K$, where explicit capacity $K$ bounds how far the producer runs ahead of the slowest reader.
From the program-local views, the compiler counts static readers per version and inserts the reverse reclamation edge that holds refill $\texttt{idx}+K$ until the fill and every static view of \texttt{idx} finish.

\paragraph{Fill-Prefix Events and Write Gating.}
Index \texttt{idx} also drives consumer-decoupled write gating.
Indexing the producer via an external permutation \texttt{c = order[idx]} decouples traversal order \texttt{idx} from source tile index \texttt{c}.
A fill-prefix event \texttt{ch.done(G)} fires once the producer's first $G$ fills along \texttt{idx} land in staging,
counting completed fills independent of downstream views or slot reuse so $G$ may exceed $K$.
Roles attach this event to an operation via \texttt{.after(event)}, with $G{=}0$ imposing no wait.
In Fig.~\ref{fig:dsl_overview}~(\dslcirc{dslGate}{3}), \texttt{ingest} binds \texttt{store(k\_app[p], k\_new).at(T+1).after(gk)},
so \texttt{.at(T+1)} sets submission order while \texttt{.after(gk)} waits on \texttt{k\_ch.done(gates.k[p])}.
Stores on \texttt{v\_ch} bind symmetrically, and writes facing multiple shared-stack read streams chain their prefix gates.
Sorting writes by nondecreasing threshold keeps a high-threshold store from blocking earlier ones inside \texttt{ingest}.

Together, these scopes expose external parameters \texttt{S}, \texttt{K}, \texttt{order}, and \texttt{gates} (defaulting to $S{=}1$, source order, and zero gates) without hard-coding hardware limits or flash array configurations, feeding lowering (\S\ref{sec:compiler}) and scheduling (\S\ref{sec:comp_policy}).

\section{Compiling Pipelines Across HBM--HBF}
\label{sec:compiler}

The compiler takes a \texttt{@kf.program} (\S\ref{sec:dsl}), compile-time \texttt{S} and \texttt{K}, and a topology descriptor.
The \texttt{order} and \texttt{gates} parameters bind at launch.
The \texttt{kf.elaborate} pass statically verifies legality and finite-ring progress (\S\ref{sec:comp_elab}).
The compiler then lowers each channel onto \texttt{SMEM-Ring} or direct/bypass \texttt{HBM-Ring} (\S\ref{sec:comp_substrates}).

\subsection{Schedule Elaboration and Safety Verification}
\label{sec:comp_elab}

Before lowering, \texttt{kf.elaborate} expands the program's loops on a bounded instance larger than the deepest local ring and channel,
infers per-load staging depths $K_{\text{infer}}$ via Eq.~\ref{eq:k_infer},
resolves each channel's static reader set,
and emits a static schedule graph.
Compile-time passes check loop-local \texttt{.at(T)} pins, index bounds, data and slot-reuse dependencies, and acyclicity.
To prevent finite-ring deadlocks, the compiler rejects any direct channel reader that holds slot $\texttt{idx} \bmod K$ while waiting on \texttt{ch.done($G$)} with $G - \texttt{idx} > K$, blocking the producer from reaching fill $G$.
Validating this bounded instance once ahead of time verifies the steady-state graph topology,
so any runtime \texttt{order} permutation over $\{0, \dots, N{-}1\}$ and acyclic non-slot-holding writer \texttt{gates} with $0 \le G_w \le N$ reuse the compiled binary safely.
Debug builds can check traces against the schedule graph (bounds, slot lifetimes, ready waits, and issue order) and flag coarse barriers.
Timed builds omit the checker (\S\ref{sec:eval_verif}).

\subsection{Lowering Across Backends and Package Topologies}
\label{sec:comp_substrates}

\begin{figure}[t]
\centering
\includegraphics[width=\columnwidth]{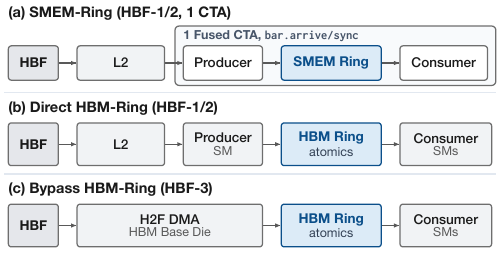}
\caption{Lowering \texttt{kf.channel(K)} to three backends.
(a)~CTA-fused \texttt{SMEM-Ring} (\texttt{bar.arrive/sync}).
(b)~Direct \texttt{HBM-Ring} via L2 and producer SMs.
(c)~HBF-3 \texttt{HBM-Ring} via base-die H2F DMA.}
\label{fig:compiler_lowering}
\end{figure}

From one verified schedule graph, the compiler lowers each \texttt{@kf.program} onto CTA-fused \texttt{SMEM-Ring}, direct \texttt{HBM-Ring} on HBF-1 and HBF-2, or base-die bypass \texttt{HBM-Ring} on HBF-3 (Fig.~\ref{fig:compiler_lowering}).
Each backend hosts its bounded ring inside standard on-chip SMEM, L2, or HBM and requires no dedicated staging SRAM on the HBF base die.
Across all targets, lowering materializes circular buffers sized to $K_{\text{infer}}$ and $K$,
replaces logical coordinates with modulo slot indices and ordered submission loops,
maps each channel's static reader count onto last-reader reclamation primitives,
and binds each \texttt{ch.done($G_w$)} edge to monotonic fill counters.

\paragraph{\texttt{SMEM-Ring} and Direct \texttt{HBM-Ring}.}
The compiler picks the GPU backend from each operator's inferred staging footprint and hardware limits.
It targets \texttt{SMEM-Ring} when all staged slots fit in per-CTA SMEM, channel barriers stay within A100's 15 named-barrier budget ($2K \le 15$, two barriers per slot), and fused role registers preserve occupancy.
Under \texttt{SMEM-Ring} (Fig.~\ref{fig:compiler_lowering}a), cooperating roles map to dedicated warp groups inside a CTA, issue \texttt{cp.async} fills into on-chip SMEM, and synchronize slot handoffs with paired PTX named barriers (\texttt{bar.arrive} and \texttt{bar.sync}), which avoids HBM ring traffic on compact GQA.
Operators that exceed SMEM, barrier, or register budgets, including wide 576-dimensional MLA, deep rings, and cross-operator weight prefetch, lower to decoupled \texttt{HBM-Ring} kernels across separate CUDA streams, as \S\ref{sec:eval_exp2} shows.
Under \texttt{HBM-Ring}, slot handoffs use ready flags with acquire--release atomics on \texttt{remaining\_consumers}, and the HBM ring can optionally pin in L2 on small working sets.

\paragraph{Direct vs.\ Cascaded Base-Die Bypass.}
Across the package topologies in \S\ref{sec:bg_hbf}, the topology descriptor (backing tier, fill engine, and ring capacity) selects how \texttt{HBM-Ring} fills reach HBM.
On direct-attached HBF-1 and HBF-2, producers run on GPU SMs and traverse L2 (Fig.~\ref{fig:compiler_lowering}b).
On cascaded HBF-3, the compiler lowers the same \texttt{kf.channel} onto a base-die bypass \texttt{HBM-Ring} (Fig.~\ref{fig:compiler_lowering}c).
Instead of launching SM producer warps that contend for L2 MSHRs and load/store units (which slows $128\;\text{MiB}$ staging below sequential execution in \S\ref{sec:eval_exp4}),
lowering maps channel fills onto base-die H2F DMA commands into a bounded HBM ring (e.g., $32\text{--}64\;\text{MiB}$ per operator, charged against HBM write bandwidth).
Downstream consumers stay unchanged, reading ready slots from HBM via the same acquire--release flags.

\paragraph{Prefix Counting and Write-Through Stores.}
On single-producer channels that fill versions in order, \texttt{ch.done($G_w$)} lowers to one monotonic \texttt{completed\_prefix} counter updated with release semantics.
On multi-CTA scans, persistent producer CTAs claim tiles along \texttt{order} from a shared atomic cursor and complete them out of order;
lowering therefore maintains one counter per deduplicated threshold (\texttt{gate\_counts[$g$]}), which each producer increments once a tile with traversal index $\texttt{idx} < G_g$ finishes loading and becomes visible in memory, so a count of $G_g$ proves fills $0 \dots G_g{-}1$ have landed.
Independent \texttt{ingest} CTAs consume host-sorted writes in nondecreasing $G_w$ order to prevent a late gate from blocking earlier banks.
They issue $4\;\text{KiB}$-aligned write-through stores (\texttt{st.global.wt}) that the base-die controller coalesces and commits without L2 write-back delay.

\section{Bank-Aware In-Kernel Scheduling}
\label{sec:comp_policy}
\label{sec:scheduling}

Bounded rings still let concurrent KV appends lock NAND banks and stall fills.
From the runtime's page-to-bank map and flash layout descriptor, \sys derives write \texttt{gates} (\S\ref{sec:sched_gating}), wave-interleaved \texttt{order} (\S\ref{sec:sched_wave}), and overlap bounds (\S\ref{sec:sched_bounds}).
This uses a host-managed placement contract, as in OCP HBF~\cite{ocp_hbf_v070,saxena2027slipstream} and similar to NVMe ZNS/FDP,
where page-to-bank striping is runtime-visible and each launch binds append writes to known target banks before issue without modifying FTL scheduling, queuing, or wear management.

\subsection{Bank-Safe Write Gating}
\label{sec:sched_gating}

On shared HBF stacks, programming or erasing locks only write $w$'s target bank set $\mathcal{B}_w = \mathrm{banks}(w)$,
while all other banks continue reading at single-page sensing latency $t_R$.
When the page-to-bank mapping stays fixed during a kernel launch and every read touching $\mathcal{B}_w$ is counted along the channel's fill sequence,
store $w$'s flash-bank read dependency clears once the last step $i$ touching $\mathcal{B}_w$ lands in staging (while $w$ still waits on its own input data and issue resources).
This gating condition holds identically whether fills arrive from GPU SMs on HBF-1/2 or from base-die H2F DMA on HBF-3.

For an $N$-tile traversal \texttt{order} indexed from $0$ to $N{-}1$,
let $\mathcal{B}_R(i) = \mathrm{banks}(\texttt{order}[i])$ denote the bank set read at step $i$.
As \texttt{ch.done($G_w$)} counts the completed fill prefix starting from step $0$,
the tightest fill-completion threshold for write $w$ is
\begin{equation}
G_w = \begin{cases}
0, & \text{if }\mathcal{B}_w\text{ is unread}, \\
1{+}\max\{i : \mathcal{B}_w \!\cap\! \mathcal{B}_R(i) \!\neq\! \emptyset\}, & \text{otherwise}.
\end{cases}
\label{eq:gw_derivation}
\end{equation}
The scheduler omits gating when $G_w = 0$ and binds store $w$ to \texttt{.after(ch.done($G_w$))} otherwise,
so each store releases upon fill completion without waiting for downstream consumers.
When multiple channels read shared stacks (such as \texttt{k\_ch} and \texttt{v\_ch}), the scheduler derives $G_w$ against every channel touching $\mathcal{B}_w$.
Because every step index $i$ lies in $\{0, \dots, N{-}1\}$,
Eq.~\ref{eq:gw_derivation} satisfies $0 \le G_w \le N$ under any fixed traversal.
Absent prior in-flight writes or unmodeled background readers,
waiting on \texttt{ch.done($G_w$)} ensures that every planned read touching $\mathcal{B}_w$ leaves HBF before write $w$ submits,
and releases $w$ at or before the sequential step-$N$ boundary.
The bank map is purely a scheduling hint.
Execution stays correct if a map entry goes stale or GC runs mid-launch, and only affected banks fall back to ONFI P/E Suspend (\sys+Susp).

\subsection{Wave-Interleaved Reordering and Portability}
\label{sec:sched_wave}

\begin{figure}[t]
\centering
\includegraphics[width=\columnwidth]{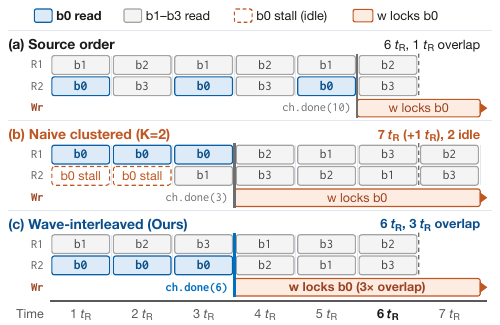}
\caption{12-tile bank-time schedule ($W{=}2$, $K{=}2$) with a \texttt{b0} write. (a)~Source order ($1\,t_R$ overlap). (b)~Naive bank clustering ($7\,t_R$ scan, $1\,t_R$ stall). (c)~Wave-interleaved order ($6\,t_R$ scan, $3\times$ overlap).}
\label{fig:wave_interleave}
\end{figure}

Eq.~\ref{eq:gw_derivation} eliminates read--write collisions under any traversal,
but source order scatters reads to a write-target bank across the scan, which pushes $G_w$ close to $N$ and leaves almost no overlap (Fig.~\ref{fig:wave_interleave}a).
For commutative reductions (output-dimension weight rows, Reduce-K GEMV, Decode-KV~\cite{dao2023flashdecoding}, and online-softmax attention~\cite{dao2022flashattention}),
the scheduler can permute \texttt{order} to finish reads on write-target banks early.
    Clustering colliding tiles upfront, however, reads one bank consecutively and serializes sensing (Fig.~\ref{fig:wave_interleave}b).

To clear reads on write-target banks without losing bank parallelism,
\sys uses a greedy \emph{wave-interleaved} reordering pass (Fig.~\ref{fig:wave_interleave}c).
The pass groups tiles into waves of effective parallel width $W$ (bounded by channel-bank concurrency and in-flight read limits),
placing at most one tile per write-target bank in each early wave and filling remaining slots with disjoint non-conflicting banks.
Write-target banks therefore finish their reads as early as single-bank sensing permits while channels stay saturated.
Non-commutative recurrent scans keep source order and use Eq.~\ref{eq:gw_derivation} for collision-free gating.

\paragraph{Topology and Array Portability.}
To keep flash array parameters out of operator code and compiled binaries, the scheduler reads a flash layout descriptor (stacks, channels, banks, page size, and $t_R$,    
$t_{\text{PROG}}$, $t_{\text{ERS}}$) alongside the page-to-bank map at launch.
Across package topologies (HBF-1/2/3) or channel--bank--page configurations ($16{\times}64$ and $32{\times}64$ at $4\;\text{KiB}$, $32{\times}128$ at $8\;\text{KiB}$),
it recomputes wave width $W$, \texttt{order}, and \texttt{gates} from the descriptor alone.
The static schedule graph stays bit-identical without operator or FTL edits.
Projection binaries stay fixed across flash arrays, and consumer kernels stay fixed across packages (\S\ref{sec:eval_exp4}).

\subsection{Write-Overlap Bounds and Regimes}
\label{sec:sched_bounds}
  
Gating guarantees stall-free reads on any scan,
but how much of the write's own latency a schedule can also hide is bounded by per-bank read sensing and write duration.
Because each bank senses one page per $t_R$, a write $w$ cannot safely start until its target bank set $\mathcal{B}_w$ finishes its planned reads.
In Fig.~\ref{fig:wave_interleave}c, bank \texttt{b0} holds three of the twelve tiles,
so no traversal clears \texttt{b0} before $3\,t_R$, leaving at most the remaining $3\,t_R$ of the $6\,t_R$ scan to overlap the write.
In general, for scan duration $T_R$, write duration $T_W$, and at most $m_w$ planned reads on any bank in $\mathcal{B}_w$,
single-bank sensing imposes the makespan lower bound
\begin{equation}
T_{\text{total}} \;\ge\; \max\big(T_R,\; m_w t_R + T_W\big).
\label{eq:overlap_bound}
\end{equation}
Eq.~\ref{eq:overlap_bound} separates two operating regimes of bank-aware scheduling.
When writes cover a sparse fraction of banks and wave reordering clears $\mathcal{B}_w$ well before $T_R$,
the write overlaps remaining reads or GPU compute, cutting makespan by up to $2\times$ below sequential execution when $T_W \approx T_R$.
When dense scans keep target banks busy near $T_R$, when writes span too many banks to clear early, or when millisecond erases far exceed a short scan ($T_W \gg T_R$),     
little write latency can be hidden by any schedule.
In those regimes, Eq.~\ref{eq:gw_derivation}'s bound $G_w \le N$ ensures makespan converges safely to sequential execution while gating shifts its payoff from makespan     
compression to protecting foreground read latency and throughput (\S\ref{sec:eval_frontier}).

\begin{table}[b]
\centering
\caption{Experimental setup.}
\label{tab:eval_setup}
\scriptsize
\setlength{\tabcolsep}{3.0pt}
\begin{tabularx}{\columnwidth}{@{}l>{\raggedright\arraybackslash}X@{}}
\toprule
\textbf{Dimension} & \textbf{Configuration} \\
\midrule
GPU target & A100 ($80\;\text{GiB}$ HBM, $40\;\text{MiB}$ L2, $960\;\text{KiB}$ MSHRs), H100 ($80\;\text{GiB}$ HBM, serving); CUDA~12.8 \\
HBF baseline & 6 stacks $\times$ $512\;\text{GiB}$ SLC, $16\;\text{ch}\times 96\;\text{GB/s}$ ($1.54\;\text{TB/s/stk}$), $4\;\text{KiB}$,~2~bufs/bank \\
Array timings & $t_R=4\;\mu\text{s}$ (sweep $4\text{--}20\;\mu\text{s}$), $t_{\text{PROG}}=200\;\mu\text{s}$, $t_{\text{ERS}}=2\;\text{ms}$ \\
Topologies & HBF-1 (GDDR), HBF-2 (HBM, direct), HBF-3 (HBM, cascaded) \\
Array configs & $8{\times}32@4\text{K}$, $16{\times}64@4\text{K}$, $16{\times}128@4\text{K}$, $32{\times}64@4\text{K}$, $32{\times}128@8\text{K}$ \\
Serving traces & Qwen \texttt{Coder}/\texttt{To-C}/\texttt{Thinking}, \texttt{Exgentic}, \texttt{AgentX}; SLO~$\text{TTFT}\le 2\;\text{s}$,~$\text{TPOT}\le 100\;\text{ms}$ \\
Models & Llama-3.1-8B~\cite{grattafiori2024llama3}/GPT-OSS-120B~\cite{openai2025gptoss}/MiniMax-M2.5~\cite{minimax2026m2} (GQA), Qwen3.8-27B~\cite{qwen2026qwen38} (GQA+GDN), DeepSeek-V4-Flash~\cite{deepseek2026v4flash} (Sparse MQA), GLM-5.3~\cite{glm2026glm5} (MLA), Kimi-K3~\cite{kimi2026k3} (MLA+KDA) \\
\bottomrule
\end{tabularx}
\end{table}

\section{Evaluation}
\label{sec:eval}
\setcounter{topnumber}{1}
\setcounter{dbltopnumber}{1}

\subsection{Methodology and Physical Calibration}
\label{sec:eval_calib}

\paragraph{Experimental Platform and Baselines.}
Table~\ref{tab:eval_setup} lists our models, HBF configuration~\cite{ocp_hbf_v070}, and simulation parameters.
We couple Accel-Sim~\cite{khairy2020accelsim,bakhoda2009gpgpusim} with closed-loop HBF-Sim~\cite{li2026hbfsim_ecnu}, modeling split L2 queues, 32~B MSHRs, page buffers, link credits, and ONFI P/E Suspend~\cite{onfi42,wu2012pesuspend}.
We target the 108-SM A100 Accel-Sim setup ($40\;\text{MiB}$ L2) for parity with SlipStream~\cite{saxena2027slipstream},
which runs its cycle-level HBF study on the same GPU.
\sys's schedules carry directly to Hopper and Blackwell GPUs,
where larger L2 caches and TMA do not eliminate HBF's tens-of-megabytes BDP or $200\;\mu\text{s}\text{--}2\;\text{ms}$ NAND write stalls.
We denote each stack layout as $\text{channels}{\times}\text{(banks/channel)}{@}\text{page size}$.
Studies of GPU L2 and MSHR contention (\S\ref{sec:eval_mshr}--\S\ref{sec:eval_exp2} and Fig.~\ref{fig:eval_bypass_layout}a) use one link-saturating $16{\times}128@4\text{K}$ stack.
Flash write-isolation studies (\S\ref{sec:eval_exp3} and the array studies in \S\ref{sec:eval_exp4}) disable L2 caching to isolate bank contention on one bank-limited $16{\times}64@4\text{K}$ stack, then sweep the remaining layouts in Table~\ref{tab:eval_setup}.
Serving (\S\ref{sec:eval_serving}) models six stacks ($4\text{--}8$ on HBF-1/2/3)
atop TokenSim~\cite{wu2025tokensim,bian2026tokensimv2,bian2026tokensimv3} (within $1\%$ of vLLM on A100),
integrating calibrated operator latencies, bank locks, and HBM pinning of pending writes across five traces~\cite{qwen_bailian_traces,weka_cctraces_2026,exgentic_traces_v2}.
All baselines run on identical inputs.
They include prefetch and fused kernels, SlipStream~\cite{saxena2027slipstream} and H3~\cite{ha2026h3} modeled from their published designs, runtime write deferral (Sequential), 3:1 channel partitioning (Static-Split), ONFI P/E-Suspend, and ungated bypass (No-Gate).

\begin{figure}[t]
\centering
\includegraphics[width=\columnwidth]{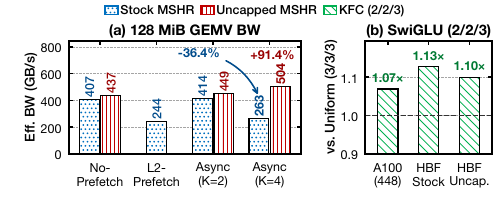}
\caption{L2 MSHR saturation on $128\;\text{MiB}$ weights and SwiGLU per-tensor depth speedup over \texttt{Uniform (3/3/3)}.}
\label{fig:eval_mshr}
\end{figure}

\paragraph{Physical A100 Calibration.}
On physical A100-SXM4 silicon, Accel-Sim matches \texttt{ptxas} registers and occupancies across all calibrated operators (GEMV, SwiGLU, GQA, MLA, and KV decode--append) and reproduces numerical outputs within $1.1\times 10^{-7}$.
Because commercial HBF hardware is unavailable, HBF-Sim models NAND timings and P/E Suspend,
while physical A100 runs directly validate HBM timing, occupancy, and \texttt{SMEM-Ring} vs.\ \texttt{HBM-Ring} selection.

\subsection{Closed-Loop MSHR Cap and Per-Tensor Staging}
\label{sec:eval_mshr}
    Because A100 L2 MSHRs cap in-flight HBF reads at $960\;\text{KiB}$, deeper
    prefetching inverts performance on read-only weights (Fig.~\ref{fig:eval_mshr}a).
    Both L2-Prefetch and four-stage \texttt{cp.async} (Async (K=4)) spread misses
    across too many distinct pages before earlier reads return, dropping bandwidth
    below two-stage Async (K=2) and even No-Prefetch.
    Lifting the MSHR cap removes these stalls and makes Async (K=4) fastest as
    expected, confirming that L2 MSHRs govern optimal prefetch depth on HBF.
    Separately, collapsing split HBM and HBF L2 queues adds up to $1.74\times$
    head-of-line blocking.

    Decoupling depth via \texttt{.at(T)} lets step spacing \texttt{S} match this MSHR
    limit while the compiler infers minimal per-tensor SMEM depths without loop
    edits.
    In SwiGLU (Table~\ref{tab:dsl_swiglu}), Uniform (3/3/3) allocates three stages
    even to early-consumed \texttt{W\_gate} and \texttt{W\_up}, capping residency at
    four CTAs per SM.
    \sys's inferred 2/2/3 depths cut SMEM by $22.2\%$ and fit a fifth CTA per SM.
    On HBF (Fig.~\ref{fig:eval_mshr}b), that extra CTA hides microsecond reads with
    more concurrent warps, helping even more under stock MSHRs where per-CTA depth is
    capped.
    On physical A100 HBM, five CTAs per SM pack $448$ CTAs into one wave on $108$ SMs
    instead of two, while matching uniform staging within $1.2\%$ on aligned shapes.

\subsection{Versioned Channels, Prefetch, and Backend Lowering}
\label{sec:eval_exp2}

\begin{figure}[t]
\centering
\includegraphics[width=\columnwidth]{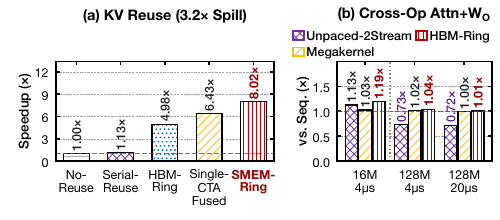}
\caption{Versioned channels on KV reuse and cross-op prefetch.}
\label{fig:eval_gqa}
\end{figure}

\begin{figure*}[t]
\centering
\includegraphics[width=\textwidth]{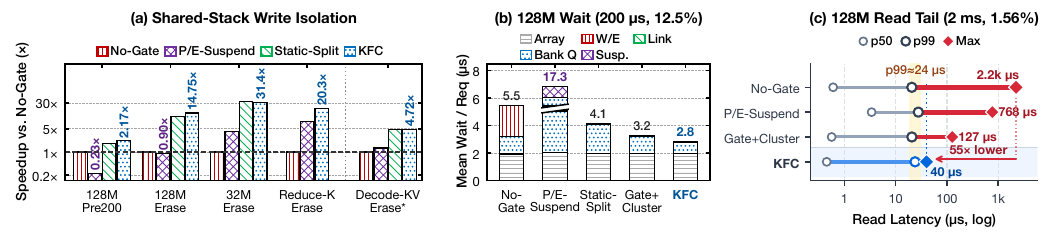}
\caption{Shared-stack write isolation (\texttt{Pre200} = $200\;\mu\text{s}$ program; $^*$ = pre-erased \texttt{No-Gate}). (a)~Speedup over \texttt{No-Gate}. (b)~Mean read wait on $128\;\text{MiB}$ weights. (c)~Read latency range under $2\;\text{ms}$ erases.}
\label{fig:eval_write}
\end{figure*}

Versioned channels eliminate redundant KV reads across heads without inflating SMEM.
To keep Accel-Sim manageable, we scale the KV prefix and L2 down by $32\times$, matching a $128\;\text{MiB}$ prefix that exceeds A100's $40\;\text{MiB}$ L2 across eight GQA heads (Fig.~\ref{fig:eval_gqa}a).
\sys-SMEM-Ring loads each page once into a shared SMEM slot and reclaims it only after all eight heads finish, beating consume-once Serial-Reuse by $7.1\times$ while decoupled \sys-HBM-Ring and Single-CTA Fused also avoid redundant reads.
Even when Serial-Reuse hits flash page buffers after L2 spills and avoids extra NAND array reads, re-fetching each page for all eight heads generates $8\times$ more sector transfers and raises link wait over $6\times$, whereas shared staging adds no extra link traffic.
Private-SMEM (batched consume-once) avoids serialization by duplicating the ring per head ($8\times$ total SMEM), yet still trails \sys-SMEM-Ring by nearly $9\%$ at equal occupancy.

The same bounded channel prefetches weights across operators without megakernel fusion.
In Fig.~\ref{fig:eval_gqa}b, the ring fits in L2 and \sys-HBM-Ring streams the next projection during HBM attention, skipping HBM write-back.
It cuts startup stalls by over $90\%$ and beats Sequential and Megakernel on $16\;\text{MiB}$ weights.
On direct paths (\S\ref{sec:comp_substrates}), $128\;\text{MiB}$ weights exceed A100's $40\;\text{MiB}$ L2, so single-step latency stays close to Sequential.
Unpaced-2Stream evicts prefetched blocks before use, saturates MSHRs, and more than doubles attention time.
Bounded staging (\texttt{K} and \texttt{.at(T)}) prevents L2 self-eviction and keeps attention interference near zero,
beating Unpaced-2Stream by up to $1.42\times$ across read latencies.
\sys reuses GPU and HBM memory and needs neither base-die staging SRAM nor offline profiling.
SlipStream~\cite{saxena2027slipstream} ($8\;\text{MB/stack}$ SRAM, $0.7\text{--}2.6\;\text{hr}$ profiling) and H3~\cite{ha2026h3} ($64\;\text{MB/stack}$) rely on dedicated SRAM for steady-state reads and remain write-blind.

Compiled backends match one schedule graph to each operator's resource limits.
A100 runs across Table~\ref{tab:eval_setup}'s six larger models show
\sys-SMEM-Ring leads on compact GQA operators that fit in SMEM,
while \sys-HBM-Ring leads by up to $1.63\times$ on wider GQA, sparse multi-query
attention (MQA), and MLA where high register pressure limits CTA fusion.
On 576-dimensional MLA, decoupling cuts registers from $84$ in Megakernel to
$32$,
lifting occupancy $2.67\times$ (from $28.1\%$ to $75.0\%$) and outperforming
fusion under microsecond flash reads.

\subsection{Shared-Stack Write Isolation for Weights and KV}
\label{sec:eval_exp3}

\begin{figure*}[t]
\centering
\includegraphics[width=\textwidth]{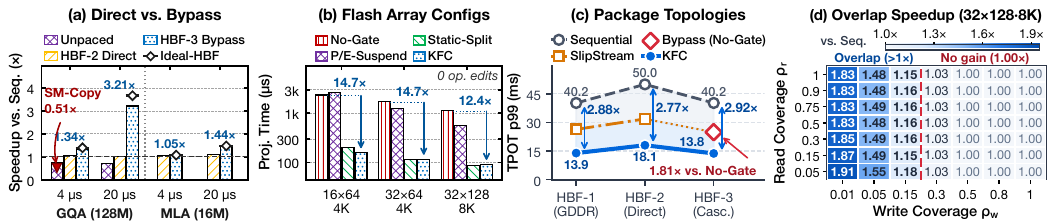}
\caption{Schedule portability across packages and flash arrays.
(a)~Direct HBF-2 vs.\ cascaded HBF-3 bypass.
(b)~$128\;\text{MiB}$ projection across array configs.
(c)~\texttt{Coder} serving across HBF-1/2/3 ($0.4\;\text{QPS}$).
(d)~$32{\times}128@8\text{K}$ overlap map ($19{,}600$ placements).}
\label{fig:eval_bypass_layout}
\end{figure*}

When weights and KV caches share HBF stacks, software write gating and
wave-interleaved ordering isolate reads without sacrificing channel bandwidth.
Across output row blocks and Reduce-K GEMV (Fig.~\ref{fig:eval_write}a), \sys
incurs zero bank conflicts or suspends and retains at least $98.3\%$ of
write-free HBF read throughput on $128\;\text{MiB}$ weights.
Here, No-Gate reflects write-blind SlipStream and H3 (and matches device
read-priority once a bank is locked).
\sys consistently outperforms No-Gate under both $200\;\mu\text{s}$ programs and $2\;\text{ms}$ erases across all weight shapes.

The wait breakdown in Fig.~\ref{fig:eval_write}b explains why each alternative
degrades read throughput.
No-Gate stalls directly on write and erase locks.
ONFI P/E-Suspend ($20\;\mu\text{s}$ pause penalty) degrades multi-page scans in
either mode.
When uncapped, repeated pauses collapse bank parallelism and inflate bank
queueing past No-Gate.
When capped, writes exhaust their suspend budget early and still stall trailing
pages.
Static-Split (3:1 channel partitioning) avoids locks and leads by $6\%$ on
under-saturated $32\;\text{MiB}$ matrices,
yet sacrificing a quarter of read channels on $128\;\text{MiB}$ layers raises
bank queueing $2.6\times$ and slows projections up to $1.27\times$.
On isolated operators, choosing between Sequential write deferral and
Static-Split trades write completion against read bandwidth, which
\S\ref{sec:eval_serving} resolves across full layers.
Under $2\;\text{ms}$ erases (Fig.~\ref{fig:eval_write}c), all policies share a
similar p99 read latency, yet kernel completion waits on the single slowest page.
Whereas No-Gate, P/E-Suspend, and gated bank clustering (Gate+Cluster) leave
severe max-latency tails,
\sys cuts peak read latency to tens of microseconds ($3.16\times$ below
Gate+Cluster) while keeping all channels active.

The same bank-aware schedule generalizes to Decode-KV
(Fig.~\ref{fig:eval_write}a).
Even under full erases, \sys outperforms pre-erased No-Gate and beats P/E-Suspend
by up to $3.60\times$ at high write density.
On single-page-per-bank decode under erases, gated \sys-SMEM-Ring beats ungated
\sys-HBM-Ring by $3.05\times$ and keeps peak latency in microseconds.
Ablating each component on Decode-KV confirms that wave-interleaved reordering
cuts makespan by $1.40\times$ ($30\%$ less HBM buffering),
per-store gating matches an oracle while reducing buffered writes by over
two-thirds,
and \sys+Susp eliminates $99\%$ of suspends from unmodeled reads.

\subsection{Base-Die Bypass, Array Portability, and Limits}
\label{sec:eval_exp4}

   \paragraph{Cascaded Base-Die Bypass Ring Staging.}
    On direct-attached HBF-2, $128\;\text{MiB}$ GQA prefetch stalls near Sequential
    (Fig.~\ref{fig:eval_bypass_layout}a) because it exceeds A100's 
    L2 and saturates MSHRs.
    Lowering the same \texttt{kf.channel} onto a cascaded HBF-3 bypass ring streams
    pages over H2F directly into a $32\;\text{MiB}$ HBM ring during attention.
    This bypass eliminates L2 MSHR contention at $7.0\%$ attention slowdown and stays
    within $4\text{--}14\%$ of Ideal-HBF across read latencies.
    On $16\;\text{MiB}$ 576-dimensional MLA, direct L2 already hides short flash
    reads,
    whereas bypass outperforms direct prefetch at longer latencies ($2.7\%$ attention
    slowdown) while keeping consumers decoupled.
    Moving the ring into HBM without DMA offload fails,
    because GPU-filled SM-Copy (Fig.~\ref{fig:eval_bypass_layout}a) still contends
    for L2 MSHRs and SM load/store slots and drops below Sequential.
    Sweeping ring size and link bandwidth shows overlap saturates at
    $32\text{--}64\;\text{MiB}$ once H2F reaches half of HBM
    bandwidth~\cite{kim2026hbf_roadmap}.
    We model HBF-3 Bypass by combining Accel-Sim kernel timings with serialized HBM
    DMA write bandwidth at one outstanding page per active bank.

    \paragraph{Portability Across Flash Array Configurations.}
    Running the same $128\;\text{MiB}$ projection binary and schedule graph across
    all three array layouts in Fig.~\ref{fig:eval_bypass_layout}b incurs zero
    conflicts or partial-page programs without operator or FTL edits.
    Recomputing wave width, read order, and write gates from the layout descriptor
    alone maintains large speedups over No-Gate under $2\;\text{ms}$ erases on every
    array.
    Widening the array to 32 channels and $8\;\text{KiB}$ pages puts fewer scan pages
    on each bank, reducing uncapped P/E-Suspend interruptions.
    Even though P/E-Suspend then runs faster than No-Gate on wider arrays, pause
    penalties still leave it over $6\times$ slower than \sys.
    Retaining all channels outperforms Static-Split on bank-limited $16{\times}64@4\text{K}$.
    On 32-channel arrays, 24 read channels saturate GPU issue bandwidth.
    \sys stays within $5\%$ of Static-Split during erases and keeps full bandwidth on write-free steps.

\begin{figure}[t]
\centering
\includegraphics[width=\columnwidth]{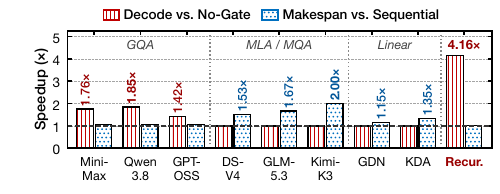}
\caption{Frontier-model and non-commutative recurrent generality (decode vs.\ No-Gate; makespan vs.\ Sequential).}
\label{fig:eval_frontier}
\end{figure}

  \paragraph{Frontier Models and Write-Overlap Limits.}
    \label{sec:eval_frontier}
    Across the six frontier attention models in Fig.~\ref{fig:eval_frontier},
    makespan speedup over Sequential matches our analytical bound
    (Eq.~\ref{eq:overlap_bound}) within $0.01\times$ because decode clears
    target-bank reads early.
    Two regimes emerge depending on whether decode time matches the erase duration.
    Long-decode MLA and sparse MQA models overlap erases with decode to cut total
    makespan, with Kimi-K3 reaching the $2\times$ bound and halving HBM write-buffer
    residency.
    Compact GQA models decode much faster than a $2\;\text{ms}$ erase, so the erase
    dominates makespan and the primary gain shifts to isolating decode latency from
    No-Gate and P/E-Suspend.
    Commutative Gated DeltaNet (GDN) and Kimi Delta Attention (KDA) heads track
    Eq.~\ref{eq:overlap_bound} within $0.05\times$ with lower HBM residency,
    while non-commutative recurrent scans preserve source order and rely on gating
    alone to isolate decode.
    On dense $16{\times}64@4\text{K}$ weight scans, a $128\;\text{MiB}$ projection
    must read $99\%$ of its tiles before releasing target banks
    (Eq.~\ref{eq:overlap_bound}),
    so single-operator makespan stays within $2\%$ of Sequential, whereas a
    $32\;\text{MiB}$ projection releases target banks at $58\text{--}75\%$ and
    overlaps trailing reads.

    The analytical wave model in Fig.~\ref{fig:eval_bypass_layout}d maps this overlap
    boundary across randomized placements on four arrays from $8{\times}32@4\text{K}$
    to $32{\times}128@8\text{K}$.
    Because Eq.~\ref{eq:gw_derivation} guarantees $G_w \le N$, no placement regresses
    below Sequential.
    Overlap depends mainly on write coverage $\rho_w$ and stays nearly invariant to
    read coverage $\rho_r$.
    Once writes touch roughly a third of banks, too few non-conflicting banks remain
    to clear target reads early and makespan converges smoothly to Sequential.
    At sparse $\rho_w$, wider arrays sustain channel concurrency after target reads
    finish, lifting overlap from modest gains on $8{\times}32@4\text{K}$ to nearly
    $2\times$ on $32{\times}128@8\text{K}$.

\subsection{End-to-End Full-Layer Production Serving}
\label{sec:eval_serving}

\begin{figure}[t]
\centering
\includegraphics[width=\columnwidth]{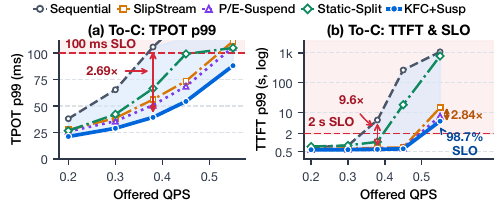}
\caption{Six-stack H100 serving of $229\;\text{GB}$ MiniMax-M2.5 on Qwen \texttt{To-C}. (a)~TPOT p99 ($100\;\text{ms}$ SLO). (b)~TTFT p99 ($2\;\text{s}$ SLO).}
\label{fig:eval_serving}
\end{figure}

We next evaluate six-stack full-layer serving under an FTL with pre-erased pools
and background garbage collection (GC), where write stalls compound into queueing
on TPOT and TTFT.
To handle asynchronous background GC, \sys+Susp pairs software write gating with
hardware P/E-Suspend as a fallback.
Because gating eliminates over $99.97\%$ of suspends with zero weight conflicts,
software-only \sys tracks \sys+Susp within $0.2\%$.
Pinning pending writes in HBM under Table~\ref{tab:eval_setup}'s SLOs, we first
evaluate beyond-HBM MiniMax-M2.5 on H100 across offered load, then sweep all five
traces and HBF-1/2/3 packages on Llama-3.1-8B.
\paragraph{Beyond-HBM Serving.}
Serving $229\;\text{GB}$ FP8 MiniMax-M2.5 on H100 (\texttt{To-C}) separates
baselines by how they handle write stalls (Fig.~\ref{fig:eval_serving}).
Sequential stalls decode behind write barriers before queueing starts, breaching
both SLOs by $0.38\;\text{QPS}$ ($2.69\times$ higher TPOT p99 than \sys+Susp).
Static-Split avoids locks by sacrificing a quarter of its read channels, yet
queueing still pushes it $1.83\times$ above \sys+Susp on TPOT p99 by
$0.45\;\text{QPS}$.
SlipStream and P/E-Suspend keep all read channels active, yet suffer
$373\text{--}446\;\text{M}$ weight conflicts at low load or repeated pauses,
pushing both past the TPOT SLO at $0.55\;\text{QPS}$.
Only \sys+Susp holds TPOT p99 within SLO at $0.55\;\text{QPS}$
($88.2\;\text{ms}$) while cutting TTFT p99 by $2.84\times$ over SlipStream.

\paragraph{Five-Trace Workload Breadth.}
On Llama-3.1-8B across all five traces, \sys+Susp beats every baseline at the knee.
On write-heavy traces, it cuts \texttt{Coder} TPOT p99 by $1.12\text{--}2.81\times$,
serves $28.4\%$ more SLO-compliant requests than SlipStream and P/E-Suspend under overload,
and lifts goodput over Static-Split by $1.10\times$ (\texttt{Coder}) and $1.71\times$ (\texttt{Thinking}).
On read-dominated \texttt{Exgentic} and \texttt{AgentX}, full channel bandwidth cuts TPOT p99 up to $1.35\times$ over Static-Split and lifts \texttt{Exgentic} goodput $1.27\times$.
Gating removes $>99.98\%$ of suspends with zero weight suspends.

\paragraph{Package Topologies and Bypass Gating.}
Across 4--8-stack HBF-1, HBF-2, and cascaded HBF-3
packages~\cite{kim2026hbf_roadmap},
\sys preserves its six-stack \texttt{Coder} TPOT p99 gains over Sequential, beats
SlipStream on every package, and outperforms ungated Bypass (No-Gate) on HBF-3
(Fig.~\ref{fig:eval_bypass_layout}c).
On high-load \texttt{To-C}, \sys likewise exceeds $2\times$ over Sequential,
whereas disabling gating on shared HBF-3 banks exposes $872.1\;\text{M}$ weight
conflicts (versus zero with \sys) and degrades TPOT and TTFT p99 by $1.56\times$
and $4.09\times$.
Package bypass and bank scheduling therefore resolve orthogonal bottlenecks.

\subsection{Programmability, Verification, and Sensitivity}
\label{sec:eval_verif}

\begin{table}[t]
\centering
\caption{\texttt{kf} DSL vs.\ device CUDA LoC and zero-edit parameters.}
\label{tab:dsl_loc}
\scriptsize
\setlength{\tabcolsep}{3.0pt}
\begin{tabular}{@{}lrrl@{}}
\toprule
\textbf{Operator} & \textbf{\texttt{kf}} & \textbf{CUDA} & \textbf{Dimensions (0 op.\ edits)} \\
\midrule
SwiGLU FFN (Listing~\ref{lst:dsl_swiglu}) & 15 & 179 & \texttt{S}, per-tensor $K_{\text{infer}}$ \\
Weight Proj.\ / Reduce-K & 17--27 & 196--326 & \texttt{S}, \texttt{order}, \texttt{gates}, 3 array configs \\
Shared-KV GQA Reuse & 27 & 152 & \texttt{K}, 2 backends, fan-out \\
Decode-KV + Append (Fig.~\ref{fig:dsl_overview}) & 27 & 215 & \texttt{S}, \texttt{K}, \texttt{order}, \texttt{gates}, 2 backends \\
\bottomrule
\end{tabular}
\end{table}

\paragraph{Programmability.}
    Across eight operator families (listed 4 in Table~\ref{tab:dsl_loc}, cross-operator prefetch,
    and front-end verified RMSNorm, prefix scan, and dequant-GEMV),
    \texttt{kf} schedules take $15\text{--}28$ lines compared to $152\text{--}326$
    lines of device CUDA.
    Changing staging depths, ring backends, package topologies, or flash array
    configurations requires zero operator edits, updating only external parameters or
    hardware descriptors.

    \paragraph{Verification and Host Overhead.}
    To test conformance to the schedule graph (\S\ref{sec:comp_elab}),
    we injected four lowering bugs (premature slot overwrite,
    skipped readiness wait, reversed issue order, and overly coarse barrier).
    The debug trace checker caught all four defects and flagged $18.3\%$ extra
    wait from the coarse barrier. Timed builds omit the checker.
    At launch, host tile reordering and gate derivation take tens of microseconds per step
    (under $1\%$ of decode latency) and scale linearly with tile count.

    \paragraph{FTL and Hardware Sensitivity.}
    \sys's gains hold across FTL maintenance and hardware variations.
    Wear rotation updates page-to-bank maps between launches, and \sys+Susp absorbs
    asynchronous GC writes ($\text{WAF}\approx 2.0$ in \S\ref{sec:eval_serving}), so
    background maintenance does not disrupt in-kernel scheduling.
    Sweeping NAND read latency from $1$ to $5\;\mu\text{s}$ and adding
    $500\;\text{ns}$ TSV/ECC delay or $40\;\mu\text{s}$ wakeup overhead scales
    speedups smoothly on A100 and H100 without changing baseline rankings.
    Finally, on H100's larger SMEM, deepening per-CTA \texttt{cp.async}
    staging from $28$ to $224\;\text{KiB}$ drops residency from eight to one
    CTA/SM, confirming \S\ref{sec:bg_pitfalls}'s SMEM bandwidth-delay wall
    persists on newer GPUs.

\section{Discussion}
\label{sec:discussion}

\paragraph{Large Write Bursts and Background Maintenance.}
When large KV write bursts touch most banks, gating converges safely to sequential execution (\S\ref{sec:eval_frontier}).
To limit HBM write-buffer residency under tight budgets and absorb asynchronous FTL garbage collection or refresh~\cite{ocp_hbf_v070}, deployments compose \sys with ONFI P/E Suspend~\cite{onfi42} (\S\ref{sec:eval_serving}).

\paragraph{Multi-Tenancy and GPU Sharing.}
The \texttt{HBM-Ring} backend launches each logical role on a dedicated CUDA stream and relies on exclusive allocation, CUDA Green Contexts, or SM partitions to avoid cross-tenant head-of-line blocking.
Under unpartitioned multi-tenancy where SM budgets cannot be isolated,
the compiler falls back to single-CTA \texttt{SMEM-Ring} or sequential launches while preserving the logical schedule.

\paragraph{Endurance and Wear Management.}
On SLC HBF, \sys schedules intra-kernel transfers without changing runtime-controlled host write volume.
Its external page-to-bank map works with runtime write-skip, wear rotation~\cite{li2026hbfsucks}, block packing, and deferred reclamation~\cite{zhong2026hbflex} when remapping occurs between launches.
In full-layer serving, \sys eliminates over $99.97\%$ of hardware P/E suspends and prevents multi-consumer NAND read amplification.

\paragraph{Extension to Other Tiered Memories.}
This work focuses on HBM--HBF GPUs, yet the scheduling abstraction in \S\ref{sec:dsl} applies wherever GPU kernels stage shared tiles from asynchronous high-latency tiers like CXL memory expanders.
Extending \sys to another medium keeps the DSL and static schedule graph intact,
while replacing the HBF scheduling pass with medium-specific conflict rules and DMA events.

\section{Related Work}
\label{sec:related}

\paragraph{HBF Systems and Simulation.}
Following OCP HBF standardization~\cite{sandisk2025hbf,ocp_hbf_v070,ilkbahar2026hbf},
recent works apply HBF to model weights, MoE experts, KV caches, and vector search~\cite{son2026exploring,hsu2026haven,yin2026hbfapps,wang2026flashaccel,kim2026dash,oliveira2026flint,ha2026h3,saxena2027slipstream,li2026hbfsucks,zhong2026hbflex}
and analyze when HBF lowers serving cost~\cite{an2026hbfcost,li2026hbfcostsim}.
Above the kernel, serving runtimes manage tier placement, reuse- or lifecycle-aware KV routing, plane-balanced allocation, session packing, and wear rotation~\cite{wang2026flashaccel,kim2026dash,li2026hbfsucks,zhong2026hbflex,yang2026lachesis,tian2026mayfly,sun2026tamer}.
Below the kernel, as coarse runtimes cannot control intra-operator prefetch timing, multi-consumer lifetimes, or per-tile bank order,
they rely on custom FTLs, hardware prefetchers, hybrid DRAM--HBF stacks, or large SRAM (up to $320\;\text{MB}$ in H3)~\cite{ha2026h3,saxena2027slipstream,oliveira2026flint,wang2026flashaccel,zhong2026hbflex,zhao2026hbfweave}.
At the compiler and kernel layer, \sys composes with runtime placement and endurance policies through its external interface.
It runs without large base-die SRAM or FTL edits.
Open-loop and standalone discrete-event simulators~\cite{hu2026hbfsim_real,mei2026hbfeventlab,zhang2026hbfdes} omit GPU queue contention.
Our Accel-Sim port extends HBF-Sim~\cite{li2026hbfsim_ecnu,khairy2020accelsim,tavakkol2018mqsim} with split L2 queues, page-buffer contention, and ONFI P/E Suspend~\cite{onfi42,wu2012pesuspend}.

\paragraph{Time-Explicit and GPU Kernel Languages.}
Prior time-explicit languages such as TauLang~\cite{yang2026taulang} expose explicit execution time on statically scheduled accelerators via pins and \texttt{domain} timelines.
\sys instead abstracts \texttt{.at(T)} into clock-free logical time on asynchronous GPUs and pairs it with cross-role dataflow,
which decouples logical schedules from \texttt{SMEM-Ring} and \texttt{HBM-Ring} lowering, as in Halide~\cite{ragankelley2013halide}. TileLens~\cite{ju2026tilelens} extends GPU DSLs and TMA with a 2D tile-major layout to eliminate intra-tile read amplification on $4\;\text{KiB}$-page HBF, which is orthogonal to and composes with \sys.

\paragraph{Tiered LLM Serving.}
Serving frameworks~\cite{kwon2023pagedattention,zheng2024sglang,qin2025mooncake,sheng2023flexgen} manage cross-tier block tables, prefetching, and eviction,
while storage studies characterize KV locality and extend SSD lifetime~\cite{chen2026storageview,irawan2026gandalf}.
These systems operate at request and block granularity above the kernel, and
\sys sits directly beneath them and executes operators under their scheduling decisions.

\section{Conclusion}
\label{sec:conclusion}

HBF adds terabyte-scale on-package capacity, but microsecond reads, finite L2 MSHRs, and millisecond write locks break HBM-aware compilers and HBF runtimes. 
\sys brings HBM--HBF I/O awareness to the kernel layer by decoupling logical schedules from GPU buffers and flash banks.
From one declarative schedule, its compiler bounds staging, reuses shared pages across consumers, and overlaps writes via write gates across \texttt{SMEM-Ring}, direct \texttt{HBM-Ring}, and HBF-3 bypass without base-die SRAM or FTL edits.

\bibliographystyle{ACM-Reference-Format}
\bibliography{references}

\end{document}